\documentclass[11pt]{article}
\usepackage[T1]{fontenc}
\usepackage[utf8]{inputenc}
\usepackage{lmodern}
\usepackage{geometry}
\usepackage{setspace}
\usepackage{amsmath,amssymb,amsthm,mathtools}
\usepackage{booktabs,graphicx,microtype,array}
\usepackage{authblk}
\usepackage[authoryear,round]{natbib}
\usepackage[hidelinks]{hyperref}
\hypersetup{pdftitle={Filter-Aware Forecast Selection for Moving Averages: Residual Overlap and Calibrated Risk Bounds},pdfauthor={Siqi Mao}}
\usepackage{enumitem}
\setlist{itemsep=2pt,topsep=3pt}
\numberwithin{equation}{section}
\newtheorem{theorem}{Theorem}[section]
\newtheorem{proposition}[theorem]{Proposition}
\newtheorem{corollary}[theorem]{Corollary}
\newtheorem{lemma}[theorem]{Lemma}
\theoremstyle{remark}

\newcommand{\E}{\mathbb{E}}
\newcommand{\Pbb}{\mathbb{P}}
\newcommand{\KL}{\mathrm{KL}}
\newcommand{\ind}{\mathbf{1}}
\newcommand{\risk}{\mathcal{R}}

\newcommand{\V}{\mathcal{V}}
\allowdisplaybreaks[2]
\begin{document}

\title{Filter-Aware Forecast Selection for Moving Averages\\[4pt]\large Residual Overlap and Calibrated Risk Bounds}

\author[1]{Siqi Mao\thanks{Corresponding author's E-mail: mden17g@gmail.com}}
\author[2]{Yaping Yuan}
\author[1]{Yixin Kang}
\author[1]{Yinpu Li}


\affil[1]{Department of Statistics, Florida State University, 600 W College Ave, Tallahassee, FL 32306, USA}
\affil[2]{Department of Mathematics and Statistics, University of Massachusetts Amherst, 710 N. Pleasant Street, Amherst, MA 01003, USA}

\maketitle

\begin{abstract}
We derive finite-sample oracle inequalities for selecting linear forecasts from a finite dictionary using a single realization of a moving-average process of arbitrary finite order. An exact lag-pair identity captures coefficient cancellation and the overlap of innovations across validation dates. For independent and identically distributed bounded or Gaussian innovations, the resulting risk bound adapts to the residual filter of each comparator. For Gaussian MA($q$) processes with unknown parameters, we characterize the worst overlap over a coefficient box and identify a maximizing vertex in closed form for one-lag forecasts. We combine conditional likelihood and residual variance bounds through an explicit allocation of the error probability. This preserves the oracle guarantee and ensures that the hybrid penalty never exceeds the likelihood baseline on any sample path. We formally verify key arguments in Lean~4 under explicit probabilistic assumptions. All 92 audited declarations pass verification without proof placeholders or nonstandard axioms. Across ten simulation designs, the median penalty reduction relative to the baseline, averaged over paths, ranges from $9.6\%$ to $44.4\%$. An application to quarterly US real GDP growth illustrates the effect of the assumed order on forecast selection.
\end{abstract}
\section{Introduction}
Forecast selection from a single time series requires comparing losses that share random shocks. A shock can enter both the target and the forecast, and their contributions can cancel. It can also affect several validation losses, with fewer shared dates near the ends of the validation window. These two effects depend on the forecast under consideration. For example, when the moving-average coefficients decay geometrically, a one-lag forecast can cancel every interior coefficient of the residual filter. A bound based on the product of the two filter norms assigns the same sensitivity to forecasts with opposite slopes of equal magnitude.

We study how these effects determine the uncertainty of empirical risk for a finite dictionary of linear forecasts. Our approach first combines the data and forecast filters, then counts the validation dates shared by each pair of residual lags. For unknown Gaussian filters we develop two ways to calibrate the resulting bound from the same observed series.

\paragraph{Related work.}
\citet{AlquierWintenberger2012} study model selection for weakly dependent forecasting, and \citet{McDonald2017} develop nonparametric time-series risk bounds. We specialize to finite filters with independent inputs to keep the exact candidate-dependent overlap. The probability arguments use established bounded-difference and Gaussian inequalities \citep{McDiarmid1989,BoucheronLugosiMassart2013}. For unknown parameters, our conditional likelihood construction applies the principle of \citet{WassermanRamdasBalakrishnan2020}. Recent work on empirical Bernstein bounds for dependent data \citep{Mirzaei2025} and self-normalization for forecasting \citep{Yuan} also uses observed variation. Here the observed variation is the centered energy of each fixed residual filter, paired with a likelihood bound under a Gaussian MA($q$) model.

\paragraph{Contributions.}
We make four contributions.
\begin{enumerate}[leftmargin=1.75em,itemsep=3pt,parsep=0pt]
\item \textbf{Exact residual overlap.} Lemma~\ref{lem:window} counts the validation dates shared by each pair of residual lags. Combining the filters before taking absolute values preserves coefficient cancellation.
\item \textbf{Filter-aware oracle inequalities.} Theorem~\ref{thm:erm} bounds excess risk in terms of the comparator's tapered residual norm. Under uniform weights, the complexity factor for $M$ forecasts evaluated at $N$ dates is $\sqrt{\log(2M/\delta)/N}$.
\item \textbf{Adaptive risk calibration for Gaussian MA($q$) processes.} Proposition~\ref{prop:box} characterizes the largest overlap on a coefficient box. Theorem~\ref{thm:hybrid} combines likelihood and residual variance bounds with a pathwise guarantee on the penalty, even when calibration and validation samples overlap. Corollary~\ref{cor:scaleonly} dispenses with coefficient bounds given a valid upper bound on the order.
\item \textbf{Machine-checked proofs in Lean~4.} We formalize residual-filter bounds, the finite-family oracle argument, and the hybrid comparison under explicit probabilistic hypotheses. Appendix~\ref{app:lean} describes the assumptions of the formal results and the axiom audit covering 92 declarations across 18 proof modules.
\end{enumerate}

We compare the calibration rules across five moving-average orders and two forecast lag orders in simulations, and examine order sensitivity on a chronological GDP test block.

\section{Framework and filter-aware sensitivity}\label{sec:setup}
\subsection{Moving-average observations and linear predictors}
For a nonnegative integer $q$, we use the standard MA($q$) representation \citep{BrockwellDavis2016}
\begin{equation}\label{eq:ma}
 X_t=\mu+\sum_{j=0}^{q}\psi_j\varepsilon_{t-j},\qquad t\in\mathbb{Z},\qquad \psi_0=1,
\end{equation}
where $(\varepsilon_t)$ is an independent and identically distributed sequence with mean zero \citep{Kallenberg2002}. We consider either of two innovation assumptions:
\begin{description}[leftmargin=1.5cm]
\item[(B)] $|\varepsilon_t|\leq a$ almost surely for a finite $a>0$;
\item[(G)] $\varepsilon_t\sim N(0,\sigma^2)$, with $\sigma>0$.
\end{description}
Assumption (B) does not specify the innovation distribution; it does require independence, not merely uncorrelated white noise. Assumption (G) allows unbounded observations and therefore does not require boundedness of the MA process. We do not posit a mixing coefficient, since the relevant independence can be recovered from the finite innovation representation.

We use a finite dictionary of linear autoregressive predictors \citep{AlquierLiWintenberger2012}. Fix a maximum allowed predictor lag $p<n$. Let $\Theta$ be a finite, nonempty subset of $\mathbb{R}^{p+1}$ with cardinality $M$. For $\vartheta=(\vartheta_0,\ldots,\vartheta_p)$, define
\begin{equation}\label{eq:predictor}
 f_\vartheta(X_{t-1},\ldots,X_{t-p})=\vartheta_0+\sum_{i=1}^{p}\vartheta_iX_{t-i}.
\end{equation}
Lower-order candidates are represented by padding the final coefficients with zeros. Thus a single finite collection may contain different forecast lag orders. Fix a deterministic enumeration of the candidates and break ties using the first minimizer. All candidates are evaluated over the same times $t=p+1,\ldots,n$, a choice that avoids comparing empirical risks with different denominators.

Let $g:\mathbb{R}\to[0,\infty)$ be convex and $H$-Lipschitz, as in the LipLoss assumption of \citet{AlquierLiWintenberger2012}, except that we allow $g(0)>0$. Thus
\begin{equation}\label{eq:lipschitz}
 |g(u)-g(v)|\le H|u-v|,\qquad u,v\in\mathbb{R}.
\end{equation}
Absolute loss $g(u)=|u|$ has $H=1$. The quantile or pinball loss \citep{KoenkerBassett1978,Gneiting2011} $g_\tau(u)=u\{\tau-\ind(u<0)\}$ has $H=\max\{\tau,1-\tau\}$ for $0<\tau<1$ because its two slopes are $\tau-1$ and $\tau$, in increasing order \citep{AlquierLiWintenberger2012}. Following \citet{AlquierLiWintenberger2012}, we define the stationary risk (the true risk under strict stationary) and the empirical risk over the common evaluation window by
\begin{equation}\label{eq:risk}
 \risk(\vartheta)=\E\,g\bigl(X_t-f_\vartheta(X_{t-1},\ldots,X_{t-p})\bigr),\quad
 r_n(\vartheta)=\frac{1}{N}\sum_{t=p+1}^{n}g\bigl(X_t-f_\vartheta(X_{t-1},\ldots,X_{t-p})\bigr),\quad N=n-p.
\end{equation}
The expectation is finite by the Lipschitz bound $g(e)\le g(0)+H|e|$ and the finite first moment of the innovations. It is independent of $t$ by strict stationarity of the innovation process and translation invariance of the filter \citep{BrockwellDavis2016}. For a data-dependent parameter, $\risk(\vartheta)$ denotes evaluation of the deterministic risk function at that parameter, equivalently the mean loss on a fresh stationary copy. The candidate class, $p$, and prior weights are deterministic and fixed before the evaluation losses are observed. For measurability, the losses are continuous in each finite innovation vector, the penalized choice uses first-minimizer tie-breaking on a finite list, and the Gibbs weights are continuous functions of the loss vector.

\subsection{The residual filter}
Extend $\psi_j$ by zero outside $0\leq j\leq q$ and set $\vartheta_i=0$ for $i>p$. Define the residual-filter coefficients
\begin{equation}\label{eq:residfilter}
 c_{\vartheta,j}=\psi_j-\sum_{i=1}^{p}\vartheta_i\psi_{j-i},\quad j=0,\ldots,q+p,
 \qquad c_{\vartheta,j}=0\ \text{otherwise}.
\end{equation}
The forecast error then has the \emph{exact} innovation representation
\begin{equation}\label{eq:error}
 X_t-f_\vartheta(X_{t-1},\ldots,X_{t-p})
 =b_\vartheta+\sum_{j=0}^{q+p}c_{\vartheta,j}\varepsilon_{t-j},\qquad
 b_\vartheta=\mu\Bigl(1-\sum_{i=1}^p\vartheta_i\Bigr)-\vartheta_0.
\end{equation}
Composition of linear filters corresponds to multiplication of their lag polynomials. If $\Psi(z)=\sum_{j=0}^q\psi_jz^j$ and $\Theta_\vartheta(z)=1-\sum_{i=1}^p\vartheta_iz^i$, then $\sum_jc_{\vartheta,j}z^j=\Psi(z)\Theta_\vartheta(z)$. An appropriate forecasting filter may cancel most of the coefficients of this product even though both component coefficient norms are large.

The innovation variables appearing in $r_n$ are precisely among $(\varepsilon_s)_{s=1-q}^{n}$. For $s\in\{1-q,\ldots,n\}$ define
\begin{equation}\label{eq:weights}
 w_{s,n}(\vartheta)=\sum_{t=p+1}^{n}|c_{\vartheta,t-s}|,
 \qquad S_n(\vartheta)=\sum_{s=1-q}^{n}w_{s,n}(\vartheta)^2.
\end{equation}
The $w_{s,n}$ quantify how frequently and how strongly the \emph{same} innovation affects the evaluation losses. Thus $S_n$ automatically includes their overlap. For comparison, the triangle inequality for vector norms gives
\begin{align}\label{eq:coarse}
 S_n(\vartheta)&\le N\|c_\vartheta\|_1^2
 \le N\|\psi\|_1^2\Bigl(1+\sum_{i=1}^{p}|\vartheta_i|\Bigr)^2,
\end{align}
where $\|\psi\|_1=\sum_{j=0}^q|\psi_j|$ and $\|c_\vartheta\|_1=\sum_{j=0}^{q+p}|c_{\vartheta,j}|$. The first inequality follows by $\max_s w_{s,n}\le\|c_\vartheta\|_1$ and $\sum_s w_{s,n}=N\|c_\vartheta\|_1$. Appendix~\ref{app:proofs} proves both inequalities directly. We call the rightmost expression the \emph{coarse proxy}; it discards cancellations and finer boundary effects. Importantly, the bound is proportional to $N$, not to the nominal dependence order $q+p$.

\begin{lemma}[Window identity]\label{lem:window}
For any finite vector $d$ of residual coefficients and $N$ consecutive evaluation dates, define
\[
 T_N(d)^2=\sum_{j,l}(1-|j-l|/N)_+|d_j||d_l|.
\]
Then $S_n(\vartheta)=N T_N(c_\vartheta)^2$ and $T_N(d)\le\|d\|_1$.
\end{lemma}
\begin{proof}
Expand the squared weights. A pair of lags $j,l$ enters once for every shock date $s$ with both $s+j$ and $s+l$ in the window. There are $(N-|j-l|)_+$ such dates. The upper bound drops the taper. Equivalently, $T_N$ is the Euclidean norm of the window sums of $|d|$ divided by $\sqrt N$.
\end{proof}
\subsection{An exact geometric-filter comparison}\label{sec:example}
For a transparent illustration, let $\psi_j=r^j$ for $0\le j\le q$, where $0<|r|<1$, and take a one-lag predictor $f_\vartheta(X_{t-1})=rX_{t-1}$ with $\mu=0$. Then
\begin{equation}\label{eq:cancellation}
 \sum_{j=0}^{q+1}c_{\vartheta,j}z^j
 =\biggl(\sum_{j=0}^q r^jz^j\biggr)(1-rz)
 =1-r^{q+1}z^{q+1}.
\end{equation}
Thus $\|c_\vartheta\|_1=1+|r|^{q+1}$, whereas the coarse bound uses
\begin{equation}\label{eq:compare}
 \|\psi\|_1(1+|r|)
 =\frac{1-|r|^{q+1}}{1-|r|}(1+|r|).
\end{equation}
For a fixed $|r|<1$, the residual norm tends to one as $q$ increases, while the coarse bound approaches $(1+|r|)/(1-|r|)$. The finite-window identity gives the additional correction
\[
 T_N(c_\vartheta)^2=1+|r|^{2(q+1)}
      +2\left(1-\frac{q+1}{N}\right)_+ |r|^{q+1}.
\]
For $N\le q+1$ the two surviving lags affect disjoint sets of innovation dates within the validation window.

\section{Concentration and oracle inequalities}\label{sec:main}
Write
\begin{equation}\label{eq:vtheta}
 v_n(\vartheta)=\frac{H^2\zeta^2}{N^2}S_n(\vartheta),\qquad
 \zeta=\begin{cases}a,&\text{under (B)},\\\sigma,&\text{under (G)}.\end{cases}
\end{equation}
In the terminology of \citet{Arbel2019}, $v_n(\vartheta)$ is a sub-Gaussian proxy variance for the empirical risk. Both innovation laws yield the same algebraic penalty after scaling by $\zeta$.

\paragraph{External concentration inputs.}
Two established independent-input inequalities are used. For a measurable function $F$ of finitely many independent random variables whose coordinate replacements change $F$ by at most $d_s$, the exponential bounded-differences inequality gives
$\E e^{\lambda(F-\E F)}\le e^{\lambda^2\sum_s d_s^2/8}$ for real $\lambda$ \citep{McDiarmid1989,BoucheronLugosiMassart2013}. See the proof of Theorem~6.2 in \citet{BoucheronLugosiMassart2013}. For a standard Gaussian vector and an $L$-Lipschitz real function under the Euclidean norm, the corresponding bound is $e^{\lambda^2L^2/2}$ \citep{BoucheronLugosiMassart2013}. Applying the Gaussian result to $-F$ handles negative temperatures. Appendix~\ref{app:lean} describes the scope of the formal checks. The general measure-theoretic tools used below (Markov's inequality, finite subadditivity, expectation of finite sums, Jensen and Cauchy--Schwarz inequalities) are standard \citep{Kallenberg2002}. The paper proves the filter-specific sensitivities and the subsequent risk inequalities.

\begin{lemma}[Predictor-specific exponential concentration]\label{lem:mgf}
Under \eqref{eq:ma}--\eqref{eq:lipschitz}, and under either (B) or (G), every $\vartheta\in\Theta$ and every $\lambda\in\mathbb{R}$ satisfy
\begin{equation}\label{eq:mgf}
 \E\exp\{\lambda[r_n(\vartheta)-\risk(\vartheta)]\}
 \le\exp\left\{\frac{\lambda^2v_n(\vartheta)}{2}\right\}.
\end{equation}
The same bound holds after reversing the sign of $r_n(\vartheta)-\risk(\vartheta)$.
\end{lemma}

The proof in Appendix~\ref{app:proofs} treats the empirical risk as a function of the \emph{independent innovations}, rather than incorrectly treating the overlapping forecast losses as independent. In particular, one shock influences the empirical risk by at most $2aH w_{s,n}(\vartheta)/N$ in case (B). The Gaussian proof uses a Euclidean Lipschitz bound.

We use the finite-class uniform deviation argument for empirical risk minimization \citep{Alquier2024}. The prior weights allocate the failure probability across forecasts. The penalty below uses the individual proxy variance from Lemma~\ref{lem:mgf}.

\begin{theorem}[Filter-aware finite-family oracle inequality]\label{thm:erm}
Let $\pi=(\pi_\vartheta)_{\vartheta\in\Theta}$ be deterministic, $\pi_\vartheta>0$, and $\sum_{\vartheta\in\Theta}\pi_\vartheta=1$. For $0<\delta<1$, define
\begin{equation}\label{eq:penalty}
 B_{n,\delta}(\vartheta)=\sqrt{2v_n(\vartheta)\log\frac{2}{\delta\pi_\vartheta}},\qquad
 \widehat\vartheta\in\mathop{\rm argmin}_{\vartheta\in\Theta}\big\{r_n(\vartheta)+B_{n,\delta}(\vartheta)\big\}.
\end{equation}
Then, with probability at least $1-\delta$, simultaneously for all $\vartheta\in\Theta$,
\begin{equation}\label{eq:finiteoracle}
 \risk(\widehat\vartheta)
 \le \risk(\vartheta)+2 B_{n,\delta}(\vartheta).
\end{equation}
In particular, if $\vartheta^*$ is a minimizer of $\risk$ over $\Theta$, then
$\risk(\widehat\vartheta)-\risk(\vartheta^*)\le 2B_{n,\delta}(\vartheta^*)$.
\end{theorem}

The theorem permits nonuniform complexity weights and joint lag selection without a common worst-case concentration constant. Crucially, the right-hand side depends on the residual filter of the \emph{comparator}, not on the largest residual norm of all candidates. For a uniform prior, the complexity factor is $\log(2M/\delta)$. No Lipschitz continuity of the predictor with respect to its inputs is imposed separately: its relevant sensitivity is already encoded by \eqref{eq:residfilter}.

\begin{corollary}[Rate for bounded residual filters]\label{cor:rate}
Suppose $q$ and $p$ may vary with $n$, $N=n-p\to\infty$, and the oracle candidate satisfies $\|c_{\vartheta^*}\|_1\le C_n$. Under a uniform prior, with probability at least $1-\delta$,
\begin{equation}\label{eq:rate}
 \risk(\widehat\vartheta)-\risk(\vartheta^*)
 \le 2\sqrt{2}\,H\zeta C_n\sqrt{\frac{\log(2M/\delta)}{n-p}}.
\end{equation}
For fixed $\delta$, bounded $H\zeta C_n$, and $p=o(n)$, the remainder is $O\bigl(\sqrt{(1+\log M)/n}\bigr)$ and vanishes if $\log M=o(n-p)$, even when $q$ grows. For $M\ge2$ this is the usual $O(\sqrt{\log M/n})$ order.
\end{corollary}

\section{Unknown parameters: conditional likelihood confidence regions}\label{sec:region}
We now construct a parameter confidence region from a single observed series, rather than treating an estimated filter as known. The construction follows the split likelihood-ratio principle of \citet{WassermanRamdasBalakrishnan2020}, who also discuss conditional likelihoods for dependent data. We use the conditional sampling law of the calibration block given the pilot. The confidence region and the concentration event will be combined without any independence assumption between them.

\subsection{Conditional density and coverage}
We use conditional densities in the sense of \citet[Ch.~6]{Kallenberg2002}. Let $U$ denote the pilot observations and $V$ the next block of $k\ge1$ observations. Suppose the family indexed by $\theta\in\mathcal D$ has a jointly measurable conditional density $p_\theta(v\mid u)$ with respect to a fixed dominating measure $\nu$ on the calibration space. Let $Q(v\mid u)$ be any measurable predictive density chosen using the pilot alone, normalized for almost every $u$. In particular, $Q=p_{\widetilde\theta(U)}$ for a measurable pilot estimator suffices. For $0<\eta<1$ define
\begin{equation}\label{eq:region}
 \mathcal D_\eta(U,V)=\{\theta\in\mathcal D:
                         p_\theta(V\mid U)\ge\eta Q(V\mid U)\}.
\end{equation}
The definition is directly evaluable using log densities. It permits a conditional numerator fitted from a different model, provided it remains a normalized conditional density.

The following conditional version of the split-likelihood coverage result \citep{WassermanRamdasBalakrishnan2020} allows any normalized pilot predictive density.

\begin{theorem}[Conditional likelihood-region coverage]\label{thm:region}
If the true parameter $\theta_0$ belongs to $\mathcal D$, then
\[
 \mathbb P_{\theta_0}\{\theta_0\in\mathcal D_\eta(U,V)\mid U\}
 \ge 1-\eta\quad\text{a.s.}
\]
and the same coverage bound holds unconditionally.
\end{theorem}
\begin{proof}
For a pilot value $u$ with normalized densities, write $B_u=\{v:p_{\theta_0}(v\mid u)<\eta Q(v\mid u)\}$. Conditional on $U=u$ the probability of exclusion is
\[
 \int_{B_u}p_{\theta_0}(v\mid u)\,d\nu(v)
 \le\eta\int_{B_u}Q(v\mid u)\,d\nu(v)\le\eta.
\]
This argument also covers zeros of the denominator without division. Integrating over the law of $U$ gives the unconditional claim by the conditional-expectation identity \citep{Kallenberg2002}. No independence of successive observations or consistency of the pilot estimator is required.
\end{proof}

\subsection{Conditional Gaussian likelihood for any finite order}
Let $q\ge1$ be fixed and let $\psi=(1,\psi_1,\ldots,\psi_q)$ in \eqref{eq:ma} be unknown. We assume (G), a stationary start and $\sigma^2>0$. An upper bound on the true order suffices, since trailing coefficients can be zero. Write $Q(V\mid U)$ for the pilot predictive density, assumed finite and positive at the observations. The likelihood calculation needs no invertibility restriction.

For $\theta=(\mu,\psi_1,\ldots,\psi_q,\sigma^2)$, independence gives the standard MA autocovariances \citep{BrockwellDavis2016}
\[
 \gamma_\theta(r)=\sigma^2\sum_{j=0}^{q-|r|}\psi_j\psi_{j+|r|}
 \quad (|r|\le q),\qquad \gamma_\theta(r)=0\quad(|r|>q).
\]
For a pilot of length $m$ followed by $k$ calibration values, set
$\Gamma=(\gamma_\theta(t-u))_{t,u=1}^{m+k}=LL^\top$ with $L$ lower triangular and positive diagonal. In any nonzero linear combination of the observations, the most recent observation with nonzero weight contributes its own independent innovation with that weight. This proves positive definiteness. For $z=L^{-1}(X-\mu\mathbf 1)$ the coordinates are independent standard normals. Applying the triangular change of variables to the Gaussian innovations likelihood \citep{BrockwellDavis2016} gives
\begin{equation}\label{eq:banded}
 \log p_\theta(V\mid U)=-\frac12\sum_{t=m+1}^{m+k}
 \left[\log(2\pi)+2\log L_{tt}+z_t^2\right].
\end{equation}
The factorization includes $U$ even though the sum only uses $V$. This preserves the dependence across the split. For fixed parameters the bandwidth is at most $q$, so banded Cholesky needs $O((m+k)(q+1)^2)$ operations \citep{BoydVandenberghe2004}.

\begin{proposition}[Density cap at any finite order]\label{prop:regioncap}
Every parameter in $\mathcal D_\eta$ satisfies
\[
 \sigma^2\le\Lambda_\eta=(2\pi)^{-1}\{\eta Q(V\mid U)\}^{-2/k}.
\]
\end{proposition}
\begin{proof}
Write $X_t=\mu+\varepsilon_t+Y_t$, where $Y_t=\sum_{j=1}^q\psi_j\varepsilon_{t-j}$. The current innovation is independent of the pair $(Y_t,X_{1:t-1})$. Using the interpretation of the squared Cholesky diagonal as a sequential prediction variance \citep{Pourahmadi1999} and Gaussian conditioning \citep{BrockwellDavis2016}, we obtain
$L_{tt}^2=\operatorname{Var}(X_t\mid X_{1:t-1})=\sigma^2+\operatorname{Var}(Y_t\mid X_{1:t-1})\ge\sigma^2$.
Each conditional normal density is at most $(2\pi\sigma^2)^{-1/2}$ by the normal density formula \citep{NIST}. Use the product of $k$ such bounds in \eqref{eq:region} and rearrange.
\end{proof}

\subsection{Coefficient uncertainty and exact worst overlap}
For the likelihood branch assume a fixed rectangular parameter set
$\mathcal B=\{\psi:\psi_0=1,\ |\psi_j|\le g_j,\ 1\le j\le q\}$
with finite $g_j\ge0$ and at least one positive $g_j$ for $j\ge1$. Put $g_0=1$ and extend both sequences by zero outside $0,\ldots,q$. This box encodes prior bounds on the MA coefficients. The scale-only result in Section~\ref{sec:hybrid} drops the box.

Index the $M$ forecasts by $i$. Write $f_i=a_{i0}+\sum_{r=1}^p A_{ir} X_{t-r}$, $u_i=(1,-A_{i1},\ldots,-A_{ip})$, and define
\begin{align}
 d_i(\psi)&=u_i*\psi,\qquad b_i=|u_i|*g,\qquad
 B_i=\|b_i\|_1=\Big(1+\sum_{r=1}^p |A_{ir}|\Big)\sum_{j=0}^q g_j,\label{eq:convenv}\\
 T_i^{\rm env}&=T_N(b_i),\qquad
 T_i^{\rm max}=\max_{\psi\in\mathcal B} T_N(d_i(\psi)).\label{eq:twoT}
\end{align}
Here $*$ denotes discrete convolution of the filter coefficients \citep{BrockwellDavis2016} and $d_i$ is the residual vector of \eqref{eq:residfilter}. The vector $b_i$ in this section bounds magnitudes, whereas the scalar $b_\vartheta$ in \eqref{eq:error} describes the mean error.

\begin{proposition}[Worst overlap on a finite MA box]\label{prop:box}
For $N\ge1$ the maximum in \eqref{eq:twoT} is attained at a vertex and
\[
 T_i^{\rm max}\le T_i^{\rm env}<B_i .
\]
For $p=1$ the first inequality is equality for every $q$. Writing $A=A_{i1}$, a maximizing vector has $\psi_j=(-1)^jg_j$ for $A\ge0$ and $\psi_j=g_j$ for $A<0$. Each forecast can use its own maximizing vertex.
\end{proposition}
\begin{proof}
For every lag, $|d_{i,j}|\le\sum_{r=0}^p|u_{i,r}|g_{j-r}=b_{i,j}$. The lag-pair weights in Lemma~\ref{lem:window} are nonnegative. They give the first inequality. Since $b_{i,0}=1$ and $b_{i,j}\ge g_j>0$ for some $j>0$, at least one positive cross term is strictly tapered, giving the second inequality.

Every window sum of absolute affine functions of the coefficient vector is nonnegative and convex. The Euclidean norm is monotone on the nonnegative orthant and convex. Its composition with these window sums, divided by $\sqrt N$, is convex by the monotone composition rule \citep{BoydVandenberghe2004}. Express any point of the box as a convex combination of vertices and apply convexity \citep{BoydVandenberghe2004}. This argument also applies to nonsymmetric boxes.

For one lag, $d_{i,0}=1$ and $d_{i,j}=\psi_j-A\psi_{j-1}$ for $1\le j\le q+1$. At the stated vertex each absolute value equals $g_j+|A|g_{j-1}$, including $j=q+1$. Thus all coefficient bounds hold with equality at the same vertex for this forecast.
\end{proof}

For $q=p=1$, the envelope is $(1,g_1+|A|,g_1|A|)$, recovering the scalar formula. For $p>1$ different lags can impose incompatible signs. Take $q=1$, $g_1=1/2$ and $A_{i1}=A_{i2}=1$. The middle residual coefficients are $\psi_1-1$ and $-1-\psi_1$. Maximizing their magnitudes requires opposite endpoints. Even the diagonal terms then give a strict loss relative to the envelope. Exact enumeration costs up to $2^q$ vertex evaluations per forecast. The convolution envelope avoids that cost and remains valid for every $p$.

\section{Combining a likelihood cap with residual variation}\label{sec:hybrid}
Use $N$ consecutive losses for selection and $n_0>h=q+p+1$ consecutive errors for scale estimation. These blocks and the likelihood data may overlap. All windows, coefficient bounds, orders, forecasts and prior weights are fixed before evaluation. Use a uniform prior, put $a_N=H\sqrt{2\log(2M/\delta)/N}$ and take $\eta,\delta>0$ with $\eta+\delta<1$. Choose $T_i=T_i^{\rm env}$ or $T_i^{\rm max}$ deterministically. The likelihood baseline and its refinement are
\[
 P_i^0=a_N B_i\sqrt{\Lambda_\eta},\qquad P_i^{\rm bd}=a_N T_i\sqrt{\Lambda_\eta}.
\]
On the likelihood coverage event both dominate the true radius $a_N\sigma T_N(d_i(\psi))$. Define $e_{it}=X_t-f_i$, $s_i=\operatorname{Var}(e_{it})=\sigma^2\|d_i(\psi)\|_2^2$. The choice $h=q+p+1$ counts possible residual coefficients, including the current innovation. In particular $h=q+2$ for a one-lag rule.

We use the Euclidean operator norm and its Rayleigh quotient characterization for positive semidefinite matrices \citep{BoydVandenberghe2004}.

\begin{lemma}[Covariance and sensitivity]\label{lem:shape}
For $K_i$ the covariance matrix of the $n_0$ errors,
$\|K_i\|_{\rm op}\le h s_i$ and $\sigma T_N(d_i(\psi))\le\sqrt{h s_i}$.
\end{lemma}
\begin{proof}
Extend a unit vector $x$ of length $n_0$ by zeros. A linear combination of the centered errors has variance
\[
 x^\top K_i x=\sigma^2\sum_s\Big(\sum_{j=0}^{h-1}d_{i,j}x_{s+j}\Big)^2
 \le \sigma^2\Big(\sum_{j=0}^{h-1}|d_{i,j}|\Big)^2\le h s_i.
\]
The first inequality follows by the triangle inequality for the translated vectors, each of norm one. The second follows by Cauchy--Schwarz \citep{BoydVandenberghe2004}. Take the supremum over $x$, then use $T_N(d_i)\le\|d_i\|_1$ for the second assertion.
\end{proof}

Let $J$ be the number of distinct slope vectors $(A_{i1},\ldots,A_{ip})$. Define the centered residual energy $S_i=\sum_{t=1}^{n_0}(e_{it}-\bar e_i)^2$, using local indices. Subtracting the mean removes any intercept, so actions with the same slope vector share one statistic and variance. For $0<\alpha<1$ define

\begin{equation}\label{eq:root}
 \frac{n_0-h}{2h}(c-1-\log c)=\log\frac{J}{(1-\alpha)\eta},\quad
 0<c<1,\qquad U_i=\frac{S_i}{c(n_0-h)} .
\end{equation}
The left side decreases continuously from infinity to zero. The intermediate value theorem \citep{Rudin1976} gives existence, and strict monotonicity gives uniqueness.
\begin{lemma}[Simultaneous scale bound]\label{lem:scale}
With probability at least $1-(1-\alpha)\eta$, $s_i\le U_i$ for every action.
\end{lemma}
\begin{proof}

Let $P=I-vv^\top$ with $v=n_0^{-1/2}\mathbf 1$. We use the standard orthogonal projection and spectral decomposition identities \citep{BoydVandenberghe2004}. Centering removes the constant mean. The eigenvalues $\lambda_l$ of $PK_iP$ lie in $[0,hs_i]$. Their sum is $n_0s_i-v^\top K_i v\ge(n_0-h)s_i$ by Lemma~\ref{lem:shape}.
By orthogonal diagonalization, the Gaussian quadratic form $S_i$ has the distribution of $\sum_l\lambda_l Z_l^2$ for independent $N(0,1)$ variables \citep{Imhof1961}. For $t\ge0$, integrating each normal density after rescaling gives the usual weighted chi-square Laplace transform \citep[see][proof of Lemma~1]{LaurentMassart2000} and the bound
\[
 \mathbb E e^{-tS_i}=\prod_l(1+2t\lambda_l)^{-1/2}
 \le (1+2ths_i)^{-(n_0-h)/(2h)}.
\]
By concavity, $x\mapsto\log(1+2tx)$ lies above its chord on $[0,hs_i]$ \citep{BoydVandenberghe2004}. Summing the chord bounds and applying the trace lower bound gives the inequality. The exponential Markov inequality \citep[Ch.~2]{BoucheronLugosiMassart2013} at $t=(1/c-1)/(2hs_i)$ bounds the probability of $S_i\le c(n_0-h)s_i$ by
$\exp\{-(n_0-h)(c-1-\log c)/(2h)\}$. Sum over the $J$ slope vectors and use \eqref{eq:root}.
\end{proof}

\begin{theorem}[Hybrid oracle inequality for Gaussian MA($q$)]\label{thm:hybrid}
Assume the true parameter lies in the stated Gaussian family with $\psi\in\mathcal B$, and the fixed design and sample size conditions of this section hold.
Put $\beta=\max_i T_i/B_i$ and fix $\alpha=\max(1/2,\beta^k)$. Define
\[
 P_i^+=a_N\min\{T_i\sqrt{\Lambda_{\alpha\eta}},\sqrt{hU_i}\},\qquad
 \hat i\in\mathop{\rm argmin}_i\{r_i+P_i^+\},
\]
where $r_i$ is the validation average of $g(e_{it})$ and $R_i=\E g(e_{it})$. Then $P_i^+\le P_i^0$ on every path. With probability at least $1-\eta-\delta$, simultaneously for every comparator $j$,
\[
 R_{\hat i}\le R_j+2P_j^+ .
\]
\end{theorem}
\begin{proof}
Proposition~\ref{prop:box} gives $\beta<1$. Since $\sqrt{\Lambda_{\alpha\eta}}=\alpha^{-1/k}\sqrt{\Lambda_\eta}$ and $\alpha^{1/k}\ge\beta$, the first branch alone implies pathwise dominance. The failure probabilities in Theorem~\ref{thm:region} and Lemma~\ref{lem:scale} are at most $\alpha\eta$ and $(1-\alpha)\eta$, respectively. On their intersection both branches dominate the true radius. Separately, apply Lemma~\ref{lem:mgf} at the fixed true parameters and take a two-sided union over actions. At cost $\delta$ this bounds every $|r_i-R_i|$ by the corresponding deterministic radius. Intersect the three events and use finite subadditivity \citep{Kallenberg2002}. Then
$R_{\hat i}\le r_{\hat i}+P_{\hat i}^+\le r_j+P_j^+\le R_j+2P_j^+$.
No conditioning on a fitted penalty enters the concentration argument.
\end{proof}
The scale statistic also yields a separate selector by allocating the entire calibration budget $\eta$ to Lemma~\ref{lem:scale}.

\begin{corollary}[Unknown coefficients without a box]\label{cor:scaleonly}
For any finite Gaussian MA order bounded by $q$, assume $n_0>q+p+1$ and retain the fixed dictionary and windows. Let $U_i^{(0)}$ denote \eqref{eq:root} at $\alpha=0$. Minimizing $r_i+P_i^{\rm sc}$ with $P_i^{\rm sc}=a_N\sqrt{hU_i^{(0)}}$ gives $R_{\hat i}\le R_j+2P_j^{\rm sc}$ simultaneously for all $j$ with probability at least $1-\eta-\delta$. No bounds on $\psi_j$ or pilot likelihood are needed.
\end{corollary}
\begin{proof}
The proof of Lemma~\ref{lem:scale} applies with error budget $\eta$ at $\alpha=0$. Lemma~\ref{lem:shape} uses only the length of the residual vector. Intersect the resulting scale event with the fixed-parameter deviation event of Theorem~\ref{thm:hybrid} and apply the same three inequalities.
\end{proof}

The likelihood refinement $P_i^{\rm bd}$ by itself yields the same oracle comparison for any $n_0$ by intersecting the likelihood and deviation events. For an unknown order bounded by a predetermined $Q_{\max}$, pad the coefficients with zeros and take $h=Q_{\max}+p+1$. The hybrid result then uses coefficient bounds through $Q_{\max}$.

\section{Numerical evidence}
The first two experiments use known filters. In the simulations, we report excess risk relative to the best candidate in the specified dictionary \citep{Alquier2024} and Monte Carlo standard errors across independent replications \citep{Morris2019}. The GDP study and the subsequent order comparisons calibrate unknown filters. The replication files contain all designs and unrounded simulation standard errors. Appendix~\ref{app:gibbs} defines the temperature and the Gibbs rule used here.
\subsection{Gaussian MA experiments}
Set $\mu=0$, $\psi_j=r^j$, $r\in\{-0.7,0.7\}$, $q\in\{2,8,16\}$, $\varepsilon_t\stackrel{\mathrm{iid}}{\sim}N(0,1)$, and $p=1$. The candidates are $f_\vartheta(X_{t-1})=\vartheta X_{t-1}$, where $\vartheta\in\{-0.95,-0.90,\ldots,0.95\}$ (39 candidates), with a uniform prior. We use absolute loss, $\delta=0.05$, and sample sizes $n\in\{100,300,600\}$. For each of the 18 designs, $600$ independent training series are generated.

By independence the residual is $N(0,\sum_j c_{\vartheta,j}^2)$ (closure of Gaussian linear combinations, \citealp{Kallenberg2002}). For $Z\sim N(0,1)$, direct integration gives $\E|Z|=2(2\pi)^{-1/2}\int_0^\infty x e^{-x^2/2}\,dx=\sqrt{2/\pi}$. Hence the population risk is
\begin{equation}\label{eq:exactgauss}
 \risk(\vartheta)=\sqrt{\frac{2}{\pi}}\left(\sum_{j=0}^{q+1}c_{\vartheta,j}^2\right)^{1/2}.
\end{equation}
We compare unpenalized empirical-risk minimization (ERM, \citealp[Definition~3]{AlquierLiWintenberger2012}), the filter-aware penalized ERM of Theorem~\ref{thm:erm}, an otherwise identical procedure replacing $S_n$ by the coarse proxy \eqref{eq:coarse}, and the Gibbs aggregate \eqref{eq:gibbs}. For the Gibbs rule we use the fixed theoretical temperature
\[\lambda=\sqrt{2\{\log M+\log(2/\delta)\}/\V_n}.\]
The dictionary, penalties and temperature are fixed before the training series is drawn. The same population-risk formula is evaluated at the aggregate slope. Excess risk is relative to the fixed grid oracle and can in principle be negative for an aggregate outside the grid.

\begin{table}[!htb]\centering\footnotesize
\caption{Gaussian absolute loss, $n=300$. Ratio is the coarse radius divided by the filter radius at the oracle. Mean excess and standard error (in parentheses) are multiplied by 1,000.}\label{tab:gauss}
\begin{tabular}{rrrcccc}\toprule
$r$ & $q$ & Ratio & ERM & Filter & Coarse & Gibbs\\\midrule
-0.7 & 2 & 2.40 & 1.88 (0.11) & 6.17 (0.01) & 116.07 (1.75) & 1.76 (0.10)\\
-0.7 & 8 & 5.23 & 2.18 (0.13) & 0.00 (0.00) & 231.44 (3.09) & 5.39 (0.20)\\
-0.7 & 16 & 5.64 & 2.24 (0.13) & 0.00 (0.00) & 251.63 (2.87) & 6.20 (0.23)\\
0.7 & 2 & 2.40 & 1.72 (0.10) & 6.15 (0.02) & 110.82 (1.70) & 1.55 (0.09)\\
0.7 & 8 & 5.23 & 1.95 (0.10) & 0.00 (0.00) & 231.61 (2.96) & 5.12 (0.18)\\
0.7 & 16 & 5.64 & 2.43 (0.16) & 0.00 (0.00) & 253.51 (2.95) & 6.51 (0.24)\\
\bottomrule\end{tabular}\end{table}
At $r=-0.7,q=8$ the exact grid optimum is $-0.7$. The filter penalty selects it on every run in Table~\ref{tab:gauss}. At $q=2$ the optimum moves to $-0.6$ and the penalty favors stronger cancellation. Unpenalized ERM then has smaller average excess. Table~\ref{tab:gauss} reports deterministic radius ratios alongside Monte Carlo estimates of excess risk.

\subsection{Bounded asymmetric innovations}
Set $r=-0.7,q=8$, $\varepsilon=Z-2/7$ for $Z\sim\mathrm{Beta}(2,5)$ with the standard beta parametrization \citep{NIST}, and use pinball loss at $0.8$ \citep{KoenkerBassett1978,Gneiting2011}. Then $H=0.8$ and $a=5/7$. Cross the 19 slopes from $-0.9$ through $0.9$ with five intercepts from $-0.1$ through $0.3$, both in steps of $0.1$. Use $\delta=0.05$ and 500 training paths per sample size. We estimate the 95 risks on a common independent sample of 400,000 innovation vectors. The minimizing slope and intercept are $(-0.7,0.1)$ for that reference sample. The reported Monte Carlo standard errors condition on this common reference sample.
\begin{table}[!htb]\centering\small
\caption{Pinball excess over the estimated grid minimum, multiplied by 1,000. Parentheses give Monte Carlo standard errors.}
\begin{tabular}{rccc}\toprule
$n$ & ERM & Filter & Coarse\\\midrule
100 & 1.06 (0.05) & 0.52 (0.04) & 14.86 (0.08)\\
300 & 0.56 (0.03) & 0.34 (0.03) & 14.22 (0.03)\\
600 & 0.41 (0.03) & 0.28 (0.03) & 14.16 (0.00)\\
\bottomrule\end{tabular}\end{table}
The filter rule improves the observed mean relative to both alternatives in these three settings. The coarse penalty can dominate differences in empirical losses. The experiment uses the true filter, so it addresses a different source of uncertainty from the next illustration.

\subsection{Quarterly US real GDP growth}\label{sec:real}
We use quarterly real GDP from the historical snapshot of \citet{statsmodels}, 1959Q1--2009Q3. We evaluate forecasts by averaging absolute and squared prediction errors (MAE and MSE, respectively) over the test block \citep{Gneiting2011}. The series of 100 times the first log difference has 202 observations. Use 100 for the pilot (through 1984Q1), 40 for calibration (through 1994Q1), 31 for validation (through 2001Q4) and 31 for testing (through 2009Q3). The 170 pre-test one-lag errors use observations 2 through 171 as targets. For this first GDP analysis assume Gaussian MA(1) with $G=\psi_1$ and $g_1=0.85$, $\eta=\delta=0.10$ and use absolute loss. Cross slopes $-0.6,-0.3,0,0.3,0.6,0.85$ with levels $0,0.5,1,1.5,2$ in $f_i=\ell_i+A_i(X_{t-1}-\ell_i)$.

Fit the pilot by Gaussian likelihood \citep{BrockwellDavis2016} using L-BFGS-B \citep{Byrd1995} with three starting values for $G$. The fitted $(\mu,G,\sigma)$ is $(0.8720,0.1988,1.0529)$. Use that fixed model for the conditional numerator, giving $\log Q=-43.2168$ and $\Lambda_\eta=1.5498$. The split is $\alpha=0.7239$ and the root is $c=0.4998$. For the plug-in benchmark we substitute the pilot estimates into the known-filter radius. The Gaussian mean row updates the one-step state while holding the pilot parameters fixed \citep{BrockwellDavis2016}.

\begin{table}[!htb]\centering\small
\caption{One chronological test block. MAE and MSE denote mean absolute and mean squared errors. Penalty is the median over all 30 actions. Dashes indicate forecasts outside the selection exercise.}\label{tab:gdp}
\begin{tabular}{lrrrrr}\toprule
Rule & Slope & Level & Penalty & MAE & MSE\\\midrule
Empirical minimizer & 0.3000 & 1.0000 & 0.0000 & 0.4830 & 0.4879\\
Pilot plug-in & 0.3000 & 1.0000 & 1.0318 & 0.4830 & 0.4879\\
Likelihood baseline & 0.0000 & 1.0000 & 2.1453 & 0.6354 & 0.7857\\
Boundary only & 0.0000 & 1.0000 & 2.1207 & 0.6354 & 0.7857\\
Hybrid & 0.3000 & 1.0000 & 1.5143 & 0.4830 & 0.4879\\
Scale only & 0.3000 & 1.0000 & 1.4424 & 0.4830 & 0.4879\\
Gaussian mean & -- & -- & -- & 0.4672 & 0.5067\\
Pilot mean & -- & -- & -- & 0.5339 & 0.6554\\
\bottomrule\end{tabular}\end{table}
\begin{figure}[!htb]\centering
\includegraphics[width=.97\linewidth]{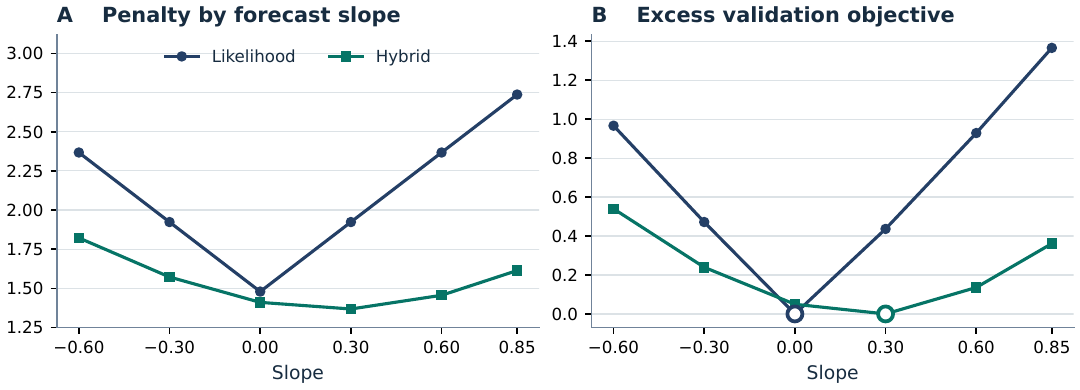}
\caption{GDP growth. Panel A plots the penalties, which are constant across levels at each slope. Panel B minimizes the validation objective over levels and subtracts each rule's own minimum. Open circles mark the minimizing slopes.}\label{fig:profile}
\end{figure}
Figure~\ref{fig:profile} shows how the penalty changes the minimizing slope. The median candidate-wise penalty reduction from the baseline is $1.14\%$ with the boundary correction alone and $25.94\%$ with the hybrid. The residual-scale branch wins for all 30 actions. The full-budget scale rule, empirical minimizer and pilot plug-in select the same forecast as the hybrid. Its MAE falls from the baseline's $0.6354$ to $0.4830$, while the Gaussian conditional mean achieves $0.4672$. The scale branch determines the change in slope on this block. Under the assumed Gaussian law, the joint confidence level for the stationary oracle comparison is $1-\eta-\delta=0.80$.

\subsection{Unknown filters across orders and forecast lags}\label{sec:highsim}
We next generate 1,000 independent paths per $(q,p)$ combination, with $q\in\{1,2,4,8,16\}$ and $p\in\{1,2\}$. Innovations are standard normal, $\mu=0$, and $\psi_j=0.7^j(-1)^{\lfloor j/2\rfloor}$. The signs change in pairs. The selector uses the order bound and the box $g_j=0.85^j$. The zero-intercept dictionary crosses first slopes $-0.8,-0.6,\ldots,0.8$ with second slopes $-0.4,0,0.4$ when $p=2$. We use $T_i^{\rm env}$, absolute loss and $\eta=\delta=0.10$.

Each path uses 100 observations for the pilot, 60 for conditional calibration and 80 for validation. All $240-p$ available residuals supply the scale statistic. With $x_t$ the centered pilot values, take the pilot mean and set $\widetilde\psi_0=1$. Clip the sample autocorrelation \citep{BrockwellDavis2016} $\sum_{t=j+1}^{100}x_t x_{t-j}/\sum_{t=1}^{100}x_t^2$ to $[-g_j,g_j]$ for each $\widetilde\psi_j$, $j\ge1$. Use $\widetilde\sigma=\sqrt{\sum x_t^2/100}/\|\widetilde\psi\|_2$. On the null event of zero pilot variance take the unit white-noise model. These moment choices define a normalized Gaussian numerator in \eqref{eq:banded}. The coverage argument requires no identification of the true MA coefficients by sample autocorrelations. We use the true filter to calculate population risks and check empirical coverage.

\begin{table}[!htb]\centering\footnotesize
\caption{Unknown Gaussian filters. Mean excess absolute risk over the grid minimum, multiplied by 1,000. Parentheses give Monte Carlo standard errors. Gain averages the within-path median of $1-P_i^+/P_i^0$. The baseline and boundary-only rules had equal mean excess to displayed precision.}\label{tab:high}
\begin{tabular}{rrrcccc}\toprule
$q$ & $p$ & Gain & ERM & Baseline & Scale only & Hybrid\\\midrule
1 & 1 & 25.8\% & 5.31 (0.33) & 111.49 (0.00) & 2.29 (0.13) & 2.27 (0.13)\\
1 & 2 & 24.5\% & 14.04 (0.55) & 141.38 (0.00) & 6.41 (0.36) & 7.18 (0.50)\\
2 & 1 & 44.4\% & 8.28 (0.37) & 22.56 (0.00) & 2.69 (0.22) & 2.62 (0.22)\\
2 & 2 & 41.4\% & 12.94 (0.73) & 77.44 (0.00) & 2.53 (0.26) & 2.41 (0.25)\\
4 & 1 & 44.1\% & 6.78 (0.34) & 29.55 (0.00) & 1.83 (0.17) & 1.82 (0.17)\\
4 & 2 & 42.0\% & 7.83 (0.49) & 177.38 (0.00) & 2.67 (0.16) & 2.69 (0.16)\\
8 & 1 & 38.0\% & 6.68 (0.36) & 31.52 (0.00) & 1.43 (0.14) & 1.39 (0.13)\\
8 & 2 & 36.5\% & 8.11 (0.45) & 207.96 (0.00) & 3.02 (0.15) & 3.01 (0.15)\\
16 & 1 & 12.1\% & 6.40 (0.32) & 31.64 (0.00) & 1.15 (0.12) & 24.50 (0.41)\\
16 & 2 & 9.6\% & 8.77 (0.49) & 209.83 (0.00) & 2.75 (0.15) & 145.67 (3.04)\\
\bottomrule\end{tabular}
\end{table}

\begin{figure}[!htb]\centering
\includegraphics[width=.98\linewidth]{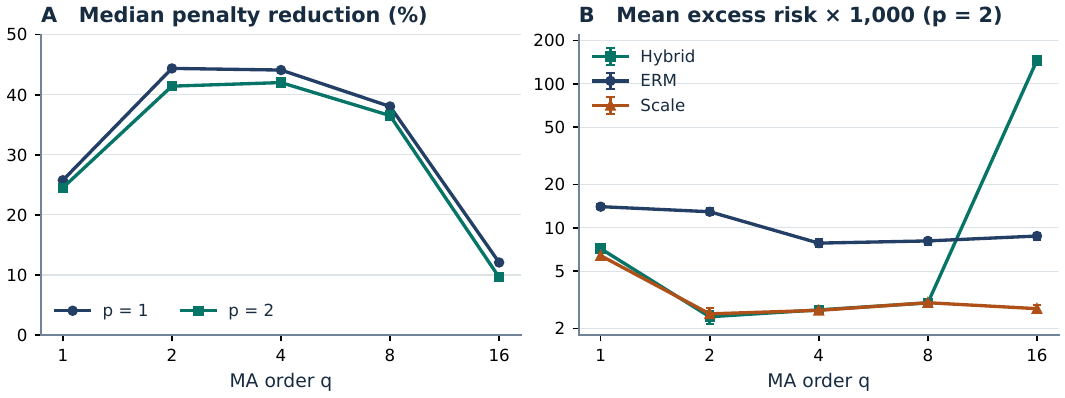}
\caption{Order sensitivity in Table~\ref{tab:high}. Panel A averages the candidate-wise median reduction over paths. Panel B uses a logarithmic vertical axis and bars of one Monte Carlo standard error.}\label{fig:high}
\end{figure}

All 10,000 paths satisfied both the simultaneous deviation bound and the oracle inequality (Table~\ref{tab:high}). The hybrid rule had smaller mean excess than ERM through $q=8$. At $q=16$ it performed worse than ERM and scale only for both lag orders. For $p=2$ the scale branch was smaller for about $63\%$ of forecast--path pairs at $q=16$, down from over $99\%$ at $q=8$. As $q$ rises from 8 to 16, $c$ falls from $0.2591$ to $0.1424$. Figure~\ref{fig:high} shows the accompanying changes in penalty reduction and mean excess risk.

\newpage
\subsection{Sensitivity of GDP selection to the assumed order}
We vary the order bound while holding the forecast exercise fixed. Set $g_j=0.85^j$ for $1\le j\le q$. For the pilot numerator we profile out the mean and innovation variance from the stationary Gaussian likelihood \citep[for profile likelihood, see][Sec.~2]{Reid2013} and retain the best converged box-constrained L-BFGS-B fit \citep{Byrd1995} initialized at $0$ and $\pm g/2$ (excluding lag zero). We fit each model on the pilot. At $q=1$ the banded calculation reproduces the six selection rows of Table~\ref{tab:gdp} at the displayed precision.

\begin{table}[!htb]\centering\small
\caption{GDP order sensitivity on the same test block. Penalties are medians across the 30 forecasts. Wins count strict selections of the scale branch. All selected levels are one.}\label{tab:gdpq}
\begin{tabular}{rrrrrrrr}\toprule
$q$ & $h$ & Baseline & Hybrid & Wins & Hybrid slope & Hybrid MAE & Scale MAE\\\midrule
1 & 3 & 2.1453 & 1.5143 & 30 & 0.3 & 0.4830 & 0.4830\\
2 & 4 & 2.9234 & 1.8292 & 30 & 0.3 & 0.4830 & 0.4830\\
4 & 6 & 4.1867 & 2.4838 & 30 & 0.3 & 0.4830 & 0.4830\\
8 & 10 & 5.7275 & 3.8934 & 30 & 0.3 & 0.4830 & 0.4830\\
16 & 18 & 6.8979 & 6.4835 & 5 & 0.0 & 0.6354 & 0.4830\\
\bottomrule\end{tabular}
\end{table}

At $q=16$ the hybrid objective selects the constant forecast, while the full-budget scale rule retains slope $0.3$. Only five forecasts use the scale branch at this order. The likelihood baseline chooses slope zero throughout. All five order specifications use the same 31 test targets.

\section{Conclusion}
Residual overlap connects the filter of a linear forecast to the sampling variation of its empirical risk. For known filters, combining coefficients before taking absolute values preserves cancellation. Counting the dates shared by each pair of lags then gives the exact finite-window correction. For unknown Gaussian filters, the conditional likelihood and residual variance bounds provide two computable estimates of the required sensitivity. Their combination yields a simultaneous oracle inequality with a pathwise upper bound on the penalty. With only an order bound, the scale-only rule retains the oracle guarantee.

The Lean~4 formalization verifies key steps in these arguments. In particular, it establishes how simultaneous coverage and concentration bounds yield the hybrid oracle comparison when each penalty component bounds the corresponding risk radius on its coverage event.

\section{Future Work}\label{sec:future}
\paragraph{Adaptive order and forecast selection.}
The analysis fixes the dictionary, validation windows and an upper bound on the MA order in advance. A useful extension would construct simultaneous guarantees across candidate windows and order bounds, accounting for misspecification when an order omits active lags. A related question concerns how to propagate pilot estimation error into a plug-in radius. The geometric example improves the constant at the usual square-root rate. Faster excess-risk rates would require additional structure on loss differences, such as a Bernstein condition \citep{Alquier2024}.

\paragraph{Calibration at higher orders.}
With $h=q+p+1$, the scale argument requires $n_0>h$. Its effective factor $(n_0-h)/h$ decreases as $h$ grows at fixed $n_0$. The coverage frequencies in Section~\ref{sec:highsim} suggest investigating sharper bounds based on the residual covariance spectrum. For multi-lag forecasts, optimizing over $2^q$ vertices can be costly, and the convolution envelope may combine incompatible signs. Algorithms exploiting sparsity or sign restrictions could narrow this gap. Extending calibration beyond Gaussian innovations would also require a replacement for the Gaussian quadratic-form argument.

\paragraph{Predictive comparisons.}
Theorem~\ref{thm:hybrid} orders the hybrid and likelihood baseline penalties. The pathwise comparison alone gives no ordering of predictive risks or of the hybrid penalty relative to the scale-only and boundary-only refinements. The reversal at $q=16$ motivates studying how the two penalties change the relative ordering of forecasts. The GDP application uses one historical test block. Its stationary guarantee depends on the assumed Gaussian model and does not certify realized test errors. Rolling evaluations across series and vintages could assess stability and isolate any incremental gain from combining the branches. Repeated independent reference samples could quantify uncertainty in the estimated pinball oracle.

\appendix
\section{Proofs}\label{app:proofs}

\subsection*{Filter identities and the overlap proxy}
Substitute \eqref{eq:ma} into the forecast definition and group the coefficient of each $\varepsilon_{t-j}$. The constant is $b_\vartheta$ and the coefficient is $\psi_j-\sum_{i=1}^p\vartheta_i\psi_{j-i}$, proving \eqref{eq:residfilter}--\eqref{eq:error}. Multiplication of the two polynomials gives the same coefficients. For each $s$, the indices $t-s$ are distinct as $t$ varies, so $w_{s,n}\le\|c_\vartheta\|_1$. Since each nonzero lag appears once at each evaluation date, finite reindexing gives $\sum_s w_{s,n}=N\|c_\vartheta\|_1$. Thus
\[
 S_n=\sum_s w_{s,n}^2\le\|c_\vartheta\|_1\sum_s w_{s,n}=N\|c_\vartheta\|_1^2.
\]
Also, by extending the coefficients by zero and translating the index,
\[
 \|c_\vartheta\|_1\le \sum_j|\psi_j|+
 \sum_{i=1}^p|\vartheta_i|\sum_j|\psi_{j-i}|
 =\|\psi\|_1(1+\textstyle\sum_i|\vartheta_i|).
\]
For \eqref{eq:cancellation}, distribute $(1-rz)$ over the finite geometric sum. All interior powers cancel, leaving $1-(rz)^{q+1}$. Taking coefficient absolute values gives $1+|r|^{q+1}$. Multiplying the scalar sum of $|r|^j$ by $1-|r|$ gives $1-|r|^{q+1}$ and proves \eqref{eq:compare}.

\begin{proof}[Proof of Lemma~\ref{lem:mgf}]
Fix $\vartheta\in\Theta$, abbreviate $c_j=c_{\vartheta,j}$, and write
\[
 F(\varepsilon_{1-q},\ldots,\varepsilon_n)
 =\frac{1}{N}\sum_{t=p+1}^n g\left(b_\vartheta+\sum_{j=0}^{q+p}c_j\varepsilon_{t-j}\right).
\]
For two innovation vectors differing only in coordinate $s$, the Lipschitz property and the triangle inequality imply
\begin{equation}\label{eq:change}
 |F(\varepsilon)-F(\varepsilon')|
 \le \frac{H}{N}\sum_{t=p+1}^n|c_{t-s}|\,|\varepsilon_s-\varepsilon'_s|
 =\frac{H}{N}w_{s,n}(\vartheta)|\varepsilon_s-\varepsilon'_s|.
\end{equation}
Under (B), the range in coordinate $s$ has width at most $2aHw_{s,n}(\vartheta)/N$. The bounded-differences moment-generating-function inequality \citep{McDiarmid1989,BoucheronLugosiMassart2013} gives, for every $\lambda\in\mathbb{R}$,
\[
 \log\E\exp\{\lambda(F-\E F)\}
 \le \frac{\lambda^2}{8}\sum_{s=1-q}^n\left(\frac{2aHw_{s,n}(\vartheta)}{N}\right)^2
 =\frac{\lambda^2a^2H^2S_n(\vartheta)}{2N^2}.
\]
This is \eqref{eq:mgf}, since $\E F=\risk(\vartheta)$ by stationarity.

Under (G), for any two complete innovation vectors the same calculation and Cauchy--Schwarz yield
\[
 |F(\varepsilon)-F(\varepsilon')|
 \le \frac{H}{N}\sum_{s=1-q}^nw_{s,n}(\vartheta)|\varepsilon_s-\varepsilon'_s|
 \le \frac{H\sqrt{S_n(\vartheta)}}{N}\|\varepsilon-\varepsilon'\|_2.
\]
Thus $F$ is Euclidean Lipschitz with constant at most $H\sqrt{S_n(\vartheta)}/N$. Apply the Gaussian mgf inequality \citep{BoucheronLugosiMassart2013} to the map $z\mapsto F(\sigma z)$. Its Lipschitz constant is at most $\sigma H\sqrt{S_n(\vartheta)}/N$, yielding
\[
 \log\E\exp\{\lambda(F-\E F)\}
 \le\frac{\lambda^2\sigma^2H^2S_n(\vartheta)}{2N^2}.
\]
The displayed estimates hold for both signs of $\lambda$, completing the proof.
\end{proof}

\begin{proof}[Proof of Theorem~\ref{thm:erm}]
For any $\vartheta$ with $v=v_n(\vartheta)>0$, the Chernoff bound \citep{BoucheronLugosiMassart2013} applied with $\lambda=\sqrt{2u/v}$ to $Y=r_n-\risk$ and to $-Y$ gives $\Pr(Y>\sqrt{2vu})\le e^{-u}$ and the corresponding lower-tail bound. If $v=0$, the mgf inequality gives $\Pr(\pm Y>x)\le e^{-\lambda x}$ for every $\lambda,x>0$. Sending $\lambda\to\infty$ and taking $x\downarrow0$ yields $Y=0$ almost surely. Thus in both cases
\[
 \Pbb\{|r_n(\vartheta)-\risk(\vartheta)|>\sqrt{2v_n(\vartheta)u}\}\le2e^{-u}.
\]
Set $u=\log\{2/(\delta\pi_\vartheta)\}$ and sum the failure probabilities over the finite family. With probability at least $1-\delta$, every $\vartheta$ satisfies both $\risk(\vartheta)\le r_n(\vartheta)+B_{n,\delta}(\vartheta)$ and $r_n(\vartheta)\le\risk(\vartheta)+B_{n,\delta}(\vartheta)$. On that same event, the defining optimization property of $\widehat\vartheta$ gives, for any comparator $\vartheta$,
\begin{align*}
 \risk(\widehat\vartheta)
 &\le r_n(\widehat\vartheta)+B_{n,\delta}(\widehat\vartheta)\\
 &\le r_n(\vartheta)+B_{n,\delta}(\vartheta)\\
 &\le \risk(\vartheta)+2B_{n,\delta}(\vartheta).
\end{align*}
The bound holds for every comparator on a common event. Evaluating it at a population-risk minimizer gives the stated excess-risk bound.
\end{proof}

\begin{proof}[Proof of Corollary~\ref{cor:rate}]
By \eqref{eq:coarse}, $v_n(\vartheta^*)\le H^2\zeta^2 C_n^2/N$. Since the logarithmic factor is positive, the square-root map preserves the inequality. Substituting this bound and $\pi_\vartheta=1/M$ into Theorem~\ref{thm:erm} gives \eqref{eq:rate}. The asymptotic statement follows because $\log(2M/\delta)=O(1+\log M)$ for fixed $\delta$, and $N/n\to1$ when $p=o(n)$.
\end{proof}

\section{A Gibbs consequence}\label{app:gibbs}
We use the Gibbs posterior \citep{Alquier2024} and its deterministic aggregate \citep{AlquierLiWintenberger2012}. For randomized forecasting with Gibbs weights, see \citet[Sec.~2.4]{AlquierWintenberger2012}.
For $\lambda>0$, form the exponential-weight posterior on the finite family,
\begin{equation}\label{eq:gibbs}
 \widehat\rho_\lambda(\vartheta)
 =\frac{\pi_\vartheta e^{-\lambda r_n(\vartheta)}}{\sum_{u\in\Theta}\pi_u e^{-\lambda r_n(u)}},\qquad
 \widetilde\vartheta_\lambda=\sum_{\vartheta\in\Theta}\widehat\rho_\lambda(\vartheta)\vartheta.
\end{equation}
The aggregate uses $f_{\widetilde\vartheta_\lambda}=\sum_\vartheta\widehat\rho_\lambda(\vartheta)f_\vartheta$, even when $\widetilde\vartheta_\lambda\notin\Theta$. Set $\V_n=\max_{\vartheta\in\Theta}v_n(\vartheta)$ and write the Kullback--Leibler divergence \citep{KullbackLeibler1951} as $\KL(\rho\Vert\pi)=\sum_\vartheta\rho_\vartheta\log(\rho_\vartheta/\pi_\vartheta)$ with $0\log(0/x)=0$ for $x>0$. The finite change-of-measure and optimality identities are proved below, including posteriors with zero masses.

We specialize the two-sided PAC-Bayes oracle argument \citep{Alquier2024} to the moment bound of Lemma~\ref{lem:mgf}. The maximum $\V_n$ accounts for the dependence induced by overlapping forecast errors.

\begin{theorem}[Gibbs aggregate]\label{thm:gibbs}
Under the assumptions of Lemma~\ref{lem:mgf}, for every fixed $\lambda>0$ and $0<\delta<1$, with probability at least $1-\delta$,
\begin{equation}\label{eq:gibbsoracle}
 \risk(\widetilde\vartheta_\lambda)
 \le\inf_{\rho\in\mathcal{P}(\Theta)}\left\{
 \sum_{\vartheta\in\Theta}\rho_\vartheta\risk(\vartheta)
 +\frac{2\{\KL(\rho\Vert\pi)+\log(2/\delta)\}}{\lambda}
 +\lambda\V_n\right\}.
\end{equation}
In particular, for any $\vartheta\in\Theta$,
\begin{equation}\label{eq:gibbspoint}
 \risk(\widetilde\vartheta_\lambda)-\risk(\vartheta)
 \le\frac{2\{\log(1/\pi_\vartheta)+\log(2/\delta)\}}{\lambda}+\lambda\V_n.
\end{equation}
\end{theorem}

For data-dependent temperature selection, a deterministic grid $\Lambda$ of $J$ temperatures can be covered by replacing $\log(2/\delta)$ with $\log(2J/\delta)$ in \eqref{eq:gibbsoracle}; the resulting simultaneous event permits data-dependent selection from that grid. This adjustment uses the finite-grid union bound of \citet[Sec.~2.1.4]{Alquier2024}. 

\begin{proof}[Proof of Theorem~\ref{thm:gibbs}]
For fixed $\lambda>0$, Lemma~\ref{lem:mgf} gives
\[
 \E\sum_{\vartheta\in\Theta}\pi_\vartheta
 \exp\{\lambda(\risk(\vartheta)-r_n(\vartheta))-\lambda^2\V_n/2\}\le1,
\]
and the same expression is bounded by one with $r_n-\risk$ in place of $\risk-r_n$. Markov's inequality and a union bound imply that, with probability at least $1-\delta$, both mixture exponentials are at most $2/\delta$. We give the finite version of the Donsker--Varadhan variational formula \citep{DonskerVaradhan1975}, following the change-of-measure argument in \citet[Lemma~2.2]{Alquier2024}. For positive $p_i$ summing to one and $q_i\ge0$ summing to one, the information inequality gives $\KL(q\Vert p)\ge0$ \citep[cf.][Example~3.19]{BoydVandenberghe2004}. Indeed, $q_i\log(q_i/p_i)\ge q_i-p_i$, using $\log x\le x-1$ (the function $x-1-\log x$ has its minimum zero at $x=1$) when $q_i>0$ and $0\ge-p_i$ when $q_i=0$. Summation proves the claim. For real numbers $x_i$, put $Z=\sum_i\pi_i e^{x_i}$ and $p_i=\pi_i e^{x_i}/Z>0$. Direct substitution gives
\[
 \KL(q\Vert p)=\KL(q\Vert\pi)-\sum_i q_i x_i+\log Z.
\]
Consequently $\sum_i q_i x_i\le\KL(q\Vert\pi)+\log Z$, with equality at $q=p$. Apply this identity to $x_\vartheta=\pm\lambda(\risk(\vartheta)-r_n(\vartheta))$ on the common mixture event. It follows, \emph{simultaneously for all probability measures $\rho$ on $\Theta$},
\begin{equation}\label{eq:two-sided-pac}
 \left|\sum_\vartheta\rho_\vartheta\{r_n(\vartheta)-\risk(\vartheta)\}\right|
 \le\frac{\KL(\rho\Vert\pi)+\log(2/\delta)}{\lambda}
 +\frac{\lambda\V_n}{2}.
\end{equation}
With $x_\vartheta=-\lambda r_n(\vartheta)$, the same KL identity gives the exact objective gap $\KL(\rho\Vert\widehat\rho_\lambda)/\lambda\ge0$, proving Gibbs optimality \citep[Lemma~2.2 and Corollary~2.3]{Alquier2024}. Further, pointwise Jensen's inequality for the convex loss holds for each fresh stationary observation vector (finite Jensen inequality, \citealp[Sec.~3.1]{BoydVandenberghe2004}). Integrating the finite sum, with the weights frozen at the observed posterior, gives
$\risk(\widetilde\vartheta_\lambda)\le\sum_\vartheta\widehat\rho_\lambda(\vartheta)\risk(\vartheta)$. Applying the upper part of \eqref{eq:two-sided-pac} to $\widehat\rho_\lambda$, the variational optimum, and the lower part of \eqref{eq:two-sided-pac} to an arbitrary $\rho$ yields
\[
 \risk(\widetilde\vartheta_\lambda)
 \le\sum_\vartheta\rho_\vartheta\risk(\vartheta)
 +\frac{2\{\KL(\rho\Vert\pi)+\log(2/\delta)\}}{\lambda}+\lambda\V_n.
\]
Take the infimum over $\rho$, or set $\rho$ to the point mass at $\vartheta$, whose KL is $\log(1/\pi_\vartheta)$. The population risk is continuous in the parameter because the Lipschitz loss gives an upper bound on the risk difference by $H\{ |\vartheta_0-\vartheta'_0|+\sum_i|\vartheta_i-\vartheta'_i|\E|X_{t-i}|\}$. The left-hand side of \eqref{eq:gibbsoracle} is thus measurable, and its infimum comparator bound is deterministic for fixed $\lambda$. The two mixture bounds define a measurable event, so the simultaneous assertion uses no uncountable union bound. A union over a deterministic temperature grid of size $J$ replaces each failure budget by $\delta/J$.
\end{proof}

\section{Formal Verification and Computational Reproducibility}\label{app:lean}

\paragraph{Scope of the formal proofs.}
Our development in Lean~4 \citep{deMouraUllrich2021} separates the probabilistic inputs from the deductions that use them. The \texttt{MAqBox} module proves the convolution bound, constructs a signed coefficient sequence attaining the one-lag envelope, and proves the strict taper and squared norm inequalities. The associated files are available from the author upon reasonable request.

\paragraph{Numerical reproduction.}
The codes are available from the author upon reasonable request.

\section*{Provenance and use of AI}
OpenAI’s ChatGPT was used to assist with grammatical corrections, language refinement, and the review of mathematical proofs for logical consistency.

\end{document}